\documentclass[reprint, preprintnumbers, aps, prd, floatfix, superscriptaddress, nofootinbib]{revtex4-2}

\usepackage{silence}
\usepackage{amssymb, amsmath, physics, graphicx, xcolor, hyperref, mathtools, orcidlink, fontawesome5}

\newcommand{\qnm}{\text{QNM}}
\newcommand{\bh}{\text{BH}}
\newcommand{\gw}{\text{GW}}
\newcommand{\cce}{\text{CCE}}
\newcommand{\gr}{\text{GR}}
\newcommand{\dw}{\text{DW}}
\newcommand{\snr}{\text{SNR}}
\newcommand{\ringdown}{\texttt{ringdown}}
\newcommand{\numpyro}{\texttt{numpyro}}
\newcommand{\sxs}{\texttt{SXS}}
\newcommand{\scipy}{\texttt{scipy}}

\newcommand{\IoA}{Institute of Astronomy, University of Cambridge, Madingley Road, Cambridge, CB3 0HA, UK}
\newcommand{\KICC}{Kavli Institute for Cosmology, University of Cambridge, Madingley Road, Cambridge, CB3 0HA, UK}
\newcommand{\DAMTP}{Department of Applied Mathematics and Theoretical Physics, Centre for Mathematical Sciences, University of Cambridge, Wilberforce Road, Cambridge, CB3 0WA, UK}

\begin{document}

\title{Black hole spectroscopy: beyond quasinormal modes}

\author{Richard Dyer\,\orcidlink{0009-0008-3720-6092}}
\email{richard.dyer@ast.cam.ac.uk}
\affiliation{\IoA}

\author{Christopher J.\ Moore\,\orcidlink{0000-0002-2527-0213}}
\email{cjm96@cam.ac.uk}
\affiliation{\IoA} 
\affiliation{\DAMTP} 
\affiliation{\KICC}

\author{Seppe J.\ Staelens\,\orcidlink{0000-0002-1262-1600}}
\email{ss3033@cam.ac.uk}
\affiliation{\DAMTP}
\affiliation{Leuven Gravity Institute, KU Leuven,
Celestijnenlaan 200D box 2415, 3001 Leuven, Belgium}

\date{\today}

\begin{abstract}
    This paper shows that black-hole ringdown---the final stage of a merger, where the gravitational-wave frequency can be described in terms of the remnant---starts $\sim 10M - 15 M$ before the peak strain.
    The early part of the ringdown contains a prompt, direct wave alongside the quasinormal modes (\qnm{}s).
    By including the direct wave, we show that ringdown analyses can be performed from earlier start times and with substantially higher signal-to-noise ratios than with \qnm{}-only models.
\end{abstract}

\maketitle

\section{Introduction} \label{sec:intro}

Gravitational-wave (\gw{}) signals from merging binary black holes (\bh{}s) are conventionally split into three phases: inspiral, merger, and ringdown \cite{Flanagan:1997sx}.
This IMR picture has proved very useful for interpreting the phenomenology of these signals.

These phases do not have precise, universally agreed-upon definitions.
The inspiral is associated with the slowly shrinking orbit of the progenitor binary, while the ringdown is associated with the remnant settling into its final state.
The merger describes the transition between these regimes, around the peak of the strain amplitude, and roughly coincides with the formation of a common apparent horizon in numerical simulations, although the latter is slicing dependent \cite{Boyle:2019kee}. 

For the purposes of this paper, we propose the following definitions in terms of the frequency of the \gw{} signal.
The inspiral is the part of the signal where the frequency can be described in terms of the binary orbit.
At leading order, the frequency and its derivative depend only on the binary separation and chirp mass \cite{Peters:1963ux, Peters:1964zz}; all details of the individual objects (the mass ratio, component spins and internal structure) are effaced from the dynamics and enter at higher orders in a perturbative description.
By contrast, the ringdown is the part of the signal for which the frequency can be described in terms of the remnant properties.
This is usually done using quasinormal modes (\qnm{}s) \cite{Vishveshwara:1970zz, Press:1971wr, Davis:1971gg, Chandrasekhar:1975zza, Berti:2005ys, Berti:2009kk}, although these do not provide a complete description;
the \qnm{} frequencies depend only on the remnant's mass and spin.
This does not imply that the ringdown forgets all details about how it formed; the \qnm{} excitation amplitudes depend on the details of the progenitor binary (see, for example, Refs.~\cite{Kamaretsos:2012bs, London:2018gaq, Borhanian:2019kxt, CalderonBustillo:2020rmh, Forteza:2022tgq, Zhu:2023fnf, Pacilio:2024tdl, Chandra:2025ipu}). 

Note that this definition of the ringdown refers only to the frequency of the \gw{} signal. 
It does \emph{not} require that the spacetime in the strong-curvature region be close to its final Kerr state.
In fact, with this definition, we will show that the ringdown starts significantly before the peak of the strain amplitude (approximately $10M-15M$ earlier, in units of the total mass) and even before a common apparent horizon forms (in the usual \sxs{} slicing \cite{Scheel:2025jct}).

The ringdown is usually modeled using \qnm{}s---eigenmodes of the wave equation for linear perturbations of the \bh{} subject to causal boundary conditions \cite{Teukolsky:1973ha}.
However, \qnm{}s do not form a complete basis, even within a linearized description; there is no part of the ringdown signal that can be fully described by a superposition of \qnm{}s \cite{Berti:2009kk}.
Nevertheless, \qnm{}s are observed to dominate much of the ringdown signal.
At late times, the \qnm{}s give way to power-law tails \cite{Price:1971fb} while at early times, around the peak strain, the ringdown contains an additional prompt, non-\qnm{} contribution.

This prompt, non-\qnm{} ringdown signal was first identified in GW250114\_082203 (hereafter GW250114) by Ref.~\cite{Lu:2025vol}.
It was initially interpreted using a perturbative model of a plunging point particle \cite{Oshita:2025qmn} (see also Refs.~\cite{Su:2026fvj, Ma:2026qbq, Kuntz:2026xep, Ma:2026hcb, Kubota:2026qjh, Sun:2026mto, Han:2026cgd, Lu:2025vol, Dyer:2026yex}).
In this interpretation, it was termed the \emph{direct wave} (\dw{}) and modeled using the angular frequency of the remnant horizon, $\Omega_{\rm H}$.
This interpretation has subsequently been questioned: for example, Ref.~\cite{DellaRocca:2026tvd} showed that horizon contributions perfectly cancel in the full Kerr waveform, and Ref.~\cite{Dyer:2026sox} argued that the signal should be understood as being associated with the remnant's light ring. 
Part of the reason for the initial horizon-frequency misinterpretation is that the frequency of the \dw{} is lower than that of any \qnm{} and happens to coincide with $\Omega_{\rm H}$ for remnants with dimensionless spins $\chi\sim 0.7$ \cite{Kankani:2026kst}.
For consistency with the existing literature, we continue to use the term \dw{}, even though the status of the plunging-point-particle model that originally inspired the name is now unclear (this is still being investigated \cite{Weller:2026wjh, Laeuger:2026nqk}) and is not used here.

The ringdown can be used to test general relativity (\gr{}) and the Kerr nature \cite{Kerr:1963ud, Robinson:1975bv, Carter:1971zc} of astrophysical \bh{}s through \bh{} spectroscopy \cite{Dreyer:2003bv, Berti:2016lat, Berti:2026} using observations from the LIGO \cite{LIGOScientific:2014pky} and Virgo \cite{VIRGO:2014yos} detectors.
By including the \dw{} in the ringdown model, we seek to improve the model accuracy, reduce the number of model parameters, and extend the validity of the model to earlier times. 
This final point has the effect of increasing the signal-to-noise ratio (\snr{}) available to the ringdown analyses.

In Sec.~\ref{sec:modeling}, we describe our model for the \dw{}.
In Sec.~\ref{sec:NR}, we validate the model against numerical simulations before applying it, in Sec.~\ref{sec:GW250114}, to GW250114 \cite{LIGOScientific:2025rid, LIGOScientific:2025wao}.

\section{Modeling the \dw{}} \label{sec:modeling}

In contrast to Ref.~\cite{Oshita:2025qmn}, we do not attempt to model the \dw{} from first principles.
Instead, we take a less ambitious approach, fitting a phenomenological model to numerical waveforms.

On general grounds, the ringdown signal is expected to be connected to the light ring of the remnant.
We extend the \dw{} model of Ref.~\cite{Dyer:2026sox}, which used a complex exponential where the real part of the frequency was a constant multiple of the light-ring frequency, $\Omega_{\rm LR}$, and the imaginary frequency was a constant multiple of the Lyapunov exponent, $\lambda_{\rm LR}$.
These constants were determined by fitting to a large number of numerical-relativity simulations.
Remarkably, they are approximately universal and insensitive to the details of the progenitor binary; by the definition given in the introduction, this allows the \dw{} to be considered part of the ringdown.

\begin{figure}[t]
    \centering
    \includegraphics[width=\linewidth]{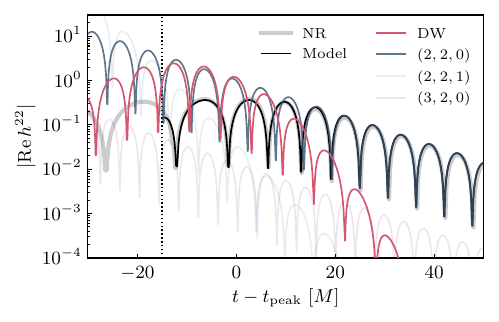}
    \caption{ \label{fig:model} 
        Log-scale plot of the strain, showing the linear (i.e.\ exponential) time dependence of the \qnm{}s compared with the parabolic (i.e.\ Gaussian) time-dependence of our \dw{} model. 
        All modes are plotted with amplitudes and phases determined by a linear-least-squares fit to the CCE:0001 simulation (shown in gray) from $t_0 = -15M$ (the vertical dotted line) which included the (2,2,0), (2,2,1) and (3,2,0) \qnm{}s and the \dw{}.
        The amplitude of the \dw{} is comparable to that of the fundamental \qnm{} before the peak strain.
    }
\end{figure}

\begin{figure}[t]
    \centering
    \includegraphics[width=\linewidth]{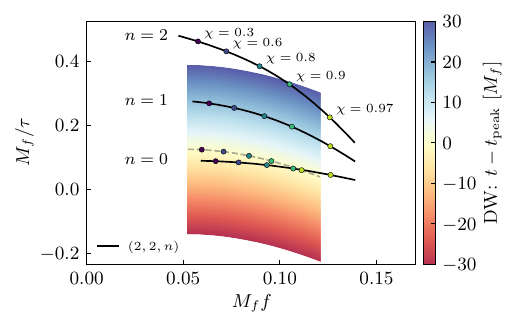}
    \caption{ \label{fig:frequency} 
        The time-varying frequency of the \dw{} compared with the $(2,2,n)$ \qnm{}s in the complex plane, $\omega=2\pi f - i/\tau$, for $n=0,1,2$. 
        Lines indicate dependence on the remnant spin with specific values indicated by colored markers.
        The \dw{} frequency moves vertically up through the colored region linearly with time, as indicated by the color bar.
        The constant-frequency ($\gamma=0$) \dw{} is indicated by the dashed line through the middle of the colored region.
    }
\end{figure}

In Ref.~\cite{Dyer:2026sox}, the \dw{} was isolated in the $\ell=|m|=2$ spherical harmonic of numerical waveforms by removing \qnm{}s using the rational filter \cite{Ma:2022wpv}.
A complex exponential was found to fit the remaining \dw{} signal well, although the imaginary part of the frequency was observed to increase with time (see Fig.~2 of Ref.~\cite{Dyer:2026sox}).
Based on these earlier findings, we use the following improved model for the \dw{}
\begin{align} \label{eq:DW}
    rh_{\dw{}}(t, \theta, \phi) = &M C_{\dw{}} \; {}_{-2}Y_{\ell m} (\theta, \phi) \times  \nonumber \\
    &\exp \bigg(\!-\!i\!\int_{t_0}^t\mathrm{d}t' \, \omega_{\dw{}}(t')
    \bigg) ,
\end{align}
which is fit to the $\ell=|m|=2$ mode.
Here, $t$ is the retarded time, $\theta,\phi$ are angular coordinates on a sphere at future null infinity, $M$ is the binary total mass, and
\begin{align} \label{eq:DWfrequency}
    \omega_{\dw{}}(t) = \alpha m \Omega_{\rm LR} - i \left[\beta \lambda_{\rm LR} + \gamma \frac{(t-t_{\rm peak})}{M_f^2}\right] .
\end{align}
The frequency of the \dw{} is explicitly related to the prograde, equatorial light ring of the Kerr remnant, which has a frequency and Lyapunov exponent given by the following functions of the final mass $M_f$ and spin $\chi_f$ of the remnant:
\begin{align}
    M_f\Omega_{\rm LR}(\chi_f) &= \frac{1}{r_{\rm LR}^{3/2}+\chi_f} , \\
    M_f\lambda_{\rm LR}(\chi_f) &=  \frac{\sqrt{3}\,(r_{\rm LR}^2 - 2r_{\rm LR} + \chi_f^2)}{r_{\rm LR}\left(2r_{\rm LR}^2 - 3r_{\rm LR} + \chi_f^2\right)},
\end{align}
where the dimensionless light ring radius is 
\begin{align}
    r_{\rm LR}(\chi_f) &= 2\Big(1+\cos\big(2\arccos(-\chi_f)/3\big)\Big) .
\end{align}
These quantities are functions of the remnant, making this signal part of the ringdown according to the definition given in the introduction.
In contrast to a \qnm{}-only model, the \dw{} model explicitly references the peak of the waveform, $t_{\rm peak}$. Here we define $t_{\rm peak}$ as the peak of the $\ell=|m|=2$ mode strain, and fit the parameters with reference to this point.

The model in Eq.~\eqref{eq:DWfrequency} allows the imaginary part of the \dw{} frequency to increase linearly with time (enforcing $\gamma>0$ ensures the \dw{} decays at late times). 
This captures the behavior observed in Fig.~2 of Ref.~\cite{Dyer:2026sox} and Fig.~3 of Ref.~\cite{Sun:2026mto}.
The constants $\alpha$, $\beta$, and $\gamma$ are approximately universal and are determined by fitting to a large number of numerical waveforms.
The calibration procedure, which does not make use of the rational filter, is described in Sec.~\ref{sec:NR}.
An example of the resulting \dw{} model is shown in Fig.~\ref{fig:model}.

The time-varying \dw{} frequency is plotted in Fig.~\ref{fig:frequency}, where it is compared with several \qnm{} frequencies.
We will sometimes compare our results with those obtained using a simpler, constant-frequency \dw{} model, corresponding to $\gamma=0$ in Eq.~\eqref{eq:DWfrequency}.

The \dw{} is added to the usual \qnm{} model to give our total model for the ringdown signal, $h_{\dw{}}+h_{\qnm{}}$, where
\begin{align}
    rh_{\qnm{}}(t, \theta, \phi) = M \sum_\alpha &C_\alpha \; {}_{-2}S_\alpha (\chi_f; \theta, \phi) \times \nonumber \\
    &\exp(-i \omega_\alpha [t-t_0]) .
\end{align}
The index $\alpha=(\ell,m,n,p)$ collects the usual four spheroidal-harmonic indices for a \qnm{}, and $t_0$ is the ringdown start time.
For the \qnm{} part of the model, we follow the notation of Ref.~\cite{Dyer:2025iwj}.
Henceforth, we identify \qnm{}s by the three indices $(\ell,m,n)$, which should be understood as referring to the prograde mode with $p=\mathrm{sign}(m)$ unless otherwise stated.

\section{Numerical Relativity} \label{sec:NR}

This section describes how the \dw{} model of Sec.~\ref{sec:modeling} is calibrated and tested against numerical waveforms. 
    
\subsection{Simulations} \label{subsec:simulations}

The waveforms used here come from the Simulating eXtreme Spacetimes (\sxs{}) catalog produced with the Spectral Einstein Code (SpEC) \cite{SXS_CCE_catalog}. 
The calibration described below uses the same simulations as Ref.~\cite{Dyer:2026sox} but with precessing and anti-aligned (relative to remnant spin) configurations excluded, leaving 114 simulations. 
Of these, 104 are extrapolated waveforms and 10 are Cauchy characteristic evolved (\cce{}) waveforms \cite{Moxon:2021gbv}. 
These span mass ratios $1 \leq q \leq  15$ and remnant spins $0.01 \leq \chi_f \leq 0.95$. 
For the extrapolated simulations, the waveforms were obtained using the \sxs{} package \cite{Boyle:2019kee, SXS_CCE_catalog}.
The public \cce{} catalog was produced with SpEC and extracted using the SpECTRE \cce{} module \cite{spectrecode, Moxon:2020gha, Moxon2023}, with the waveforms processed following Ref.~\cite{Dyer:2025iwj}.

\subsection{Calibration} \label{subsec:calibration}

The model for the \dw{} frequency in Eq.~\eqref{eq:DWfrequency} contains three constants $(\alpha, \beta, \gamma)$ which are not predicted from first principles but are assumed to be universal properties of the remnant \bh{} and independent of its mass and spin. 
These are learned from a catalog of numerical simulations and then fixed in subsequent analyses.
We work with the $(\ell, m) = (2, 2)$ spherical harmonic of the strain, $h$.

\begin{figure}
    \centering
    \includegraphics[width=0.5\textwidth]{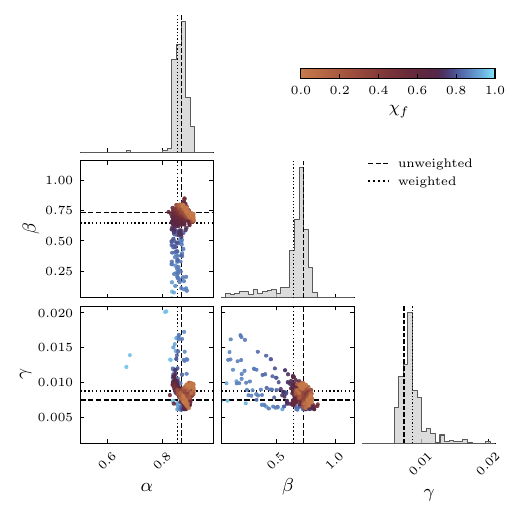}
    \caption{ \label{fig:parameter_training} 
        The \dw{} parameters $(\alpha, \beta, \gamma)$, obtained from each of the $114$ simulations, at each start time, described in Sec.~\ref{subsec:simulations} are plotted. 
        These points are highly clustered, particularly in the $\alpha$ parameter which controls the real part of the frequency.
        Points are colored by the remnant spin of the \bh{}. 
        There is a small tail in the parameters $\beta, \gamma$ that control the imaginary part of the frequency at high remnant spins. 
    }
\end{figure}

The model used for calibration consists of the $(2,2,0)$, $(2,2,1)$ prograde and retrograde \qnm{}s together with the prograde $(3,2,0)$ and the \dw{}.
The frequency of the \dw{} is known for fixed $(\alpha, \beta, \gamma, M_f, \chi_f)$; therefore, the model is linear in its complex amplitudes and the best fitting amplitudes for any window are found using a linear least-squares algorithm. 
The calibration is performed for all 114 simulations at start times $t_0 \in \{-15, -10, -5, 0\}M_f$ using a window length of $T=100M_f$. 
Over each window, the quality of fit to simulation $i$ at start time $k$ is assessed using the sum of the squared residuals $R_{ik} = \sum_n |\mathfrak{h}(t_n) - h(t_n)|^2  /  \sum_n |\mathfrak{h}(t_n)|^2$, where $\mathfrak{h}$ is the numerical waveform and $h$ the best-fitting model from the least-squares fit. 
The constants that minimize $R_{ik}$ for each simulation are plotted in Fig.~\ref{fig:parameter_training}. 
To obtain a single set of universal constants, we minimize the geometric mean of $R_{ik}$ over all $i, \, k$ (to ensure each simulation and window contributes through its relative improvement). This final non-linear minimization step was performed using the \scipy{} implementation of the Nelder--Mead method. 

In general, the constants plotted in Fig.~\ref{fig:parameter_training} tightly cluster around fixed values, especially for the $\alpha$ parameter which controls the real part of the frequency and is expected to be most constrained in real observations.
However there is a small systematic drift in the $\beta$ and $\gamma$ parameters at higher spins. 
This is a limitation of the model.
In principle the spin-dependence of $\beta$ and $\gamma$ could be included in a future model for the \dw{}; however, for this first attempt, we follow the conceptually simpler approach of fixing these values. 
On Fig.~\ref{fig:parameter_training}, lines indicate the fixed, universal values for these constants.
These values depend on the distribution of spins in the training data and are not necessarily representative of the distribution of observed mergers. 
To alleviate this bias, each simulation's `importance' to the geometric mean is weighted by a ratio of a Gaussian centered on $\chi_f = 0.69$ with standard deviation $\sigma = 0.1$ to the kernel density estimate of the catalog's remnant spin distribution. This $\chi_f$ is chosen because it is the remnant spin of a quasicircular, non-precessing, non-spinning, equal-mass binary \cite{Scheel:2008rj}.
The choice of distribution is also motivated by the inferred astrophysical population which puts most remnant spins at around this value \cite{LIGOScientific:2025slb}. 
Applying this weighting shifts the values of $(\alpha, \beta, \gamma)$, indicated by the dotted line in Fig.~\ref{fig:parameter_training}. 
This yields the following values for the constants,
\begin{align}
    (\alpha, \beta, \gamma) = (0.855, 0.65, 0.0088). \label{eq: abg strain}
\end{align}
Several choices go into the determination of these constants and the values obtained depend weakly on these. 
The constants are reported to the number of significant figures supported by the precision of the per-fit values in Fig.~\ref{fig:parameter_training}. 
We check the sensitivity of our results to the parameters given above in App.~\ref{app:sensitivity}.
Henceforth, we model the \dw{} as having these constants. 
We compare these results with the zeroth-order light ring model labeled as \dw{} $(\gamma =0)$.
This model uses the same trained parameters $(\alpha, \beta)$ but fixes $\gamma =0$. 
Hence, the constant-frequency \dw{} model reduces to a damped sinusoid with fixed frequency.
The model is conceptually the same as that used in Ref.~\cite{Dyer:2026sox}, where the model was identified by applying the rational filter to the waveform and extracting the instantaneous frequency.
However, we stress that, in this work, the \dw{} model is identified and trained using a purely time-domain analysis of the waveform (which does not use the rational filter). 
While the two models are similar, artifacts left over from the rational filter in the analysis of Ref.~\cite{Dyer:2026sox}, combined with the training choices described above, result in slightly different $\alpha, \beta$ to Ref.~\cite{Dyer:2026sox}.

\subsection{Numerical relativity results}

This section applies the calibrated \dw{} model to the strain of the numerical simulation \cce{}:0001, a quasicircular, nonprecessing, non-spinning binary with remnant spin $\chi_f = 0.69$, closest to the mergers targeted by the weighted parameters $(\alpha, \beta, \gamma)$. 
We use a white noise prescription for the numerical uncertainty and perform fits using the Bayesian inference tools developed in Ref.~\cite{Dyer:2025iwj}. 
Times are in units of the total mass $M$ of the simulation, measured from the peak of the strain. 

\begin{figure}[t]
    \centering
    \includegraphics[width=\linewidth]{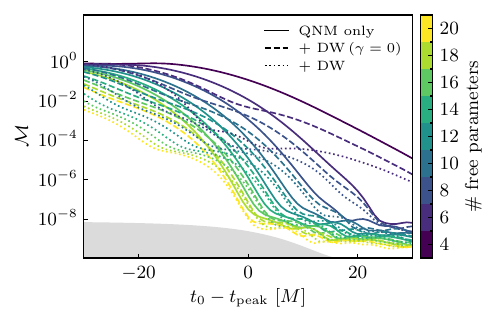}
    \caption{ \label{fig:mismatch} 
        Mismatch as a function of start time. Line color indicates the number of free parameters in the model. Each term in the model described in the text (\qnm{} or \dw{}) contains two free parameters; the real and imaginary parts of their complex amplitude. The gray shaded region shows the mismatch between the two highest resolutions after aligning them in time and phase.
    }
\end{figure}

First, the quality of the fit to the numerical data is assessed using the mismatch, evaluated with a white-noise inner product, between the maximum-likelihood model and the numerical waveform. Fig.~\ref{fig:mismatch} shows the mismatch as a function of the ringdown start time for three models: 
\begin{enumerate}
    \item overtone models with $(2,2,n)$ for $n \in \{0,1,\dots,N\}$ plus $(3,2,0)$,
    \item the same \qnm{} models as in point 1.\ with the constant-frequency ($\gamma=0$) \dw{} term added,
    \item the same \qnm{} models as in point 1.\ with the varying-frequency \dw{} term added. 
\end{enumerate}
\begin{figure*}
    \centering
    \includegraphics[width=0.99\textwidth]{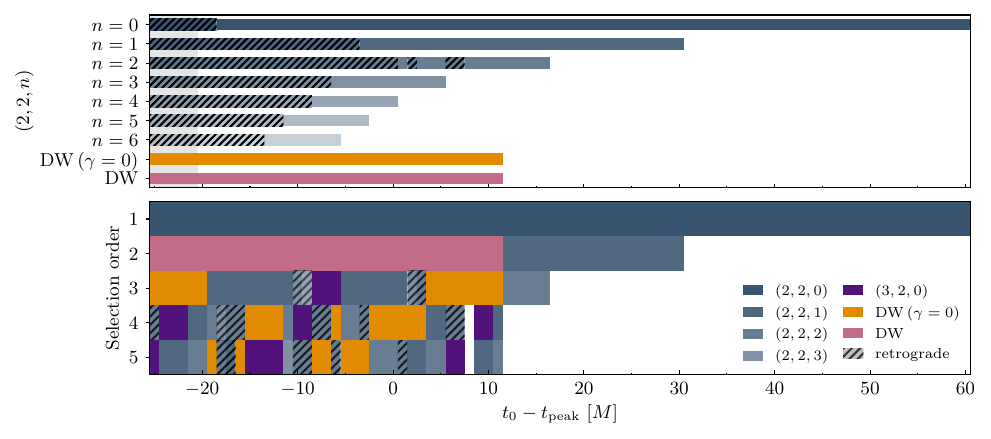}
    \caption{\label{fig:mode_content} 
    \textbf{Top:} Mode content plot for the \cce{}:0001 simulation strain with a white noise uncertainty model. 
    Horizontal lines indicate when a particular mode is identified in the numerical signal; this plot follows the conventions for mode content plots in Ref.~\cite{Dyer:2025hdt}.
    The Bayes factor confidently identifies the \dw{} for all start times $t_0 \lesssim 11M$. 
    \textbf{Bottom:} The order in which modes are selected, which is a good proxy for the relative importance of modes in the model. The \dw{} term is the second most important term up until $t_0 \approx 11M$ at which point it is no longer selected and the $(2,2,1)$ overtone takes over. 
    The shaded gray region indicates very early start times where the Bayesian posterior predictive check described in Refs.~\cite{Dyer:2025iwj, Dyer:2025hdt} fails, indicating that none of the ringdown models considered give an adequate fit to the data at earlier start times.
    }
\end{figure*}
In each case, $N$ is varied from 0 to 7 (in a similar manner to Fig.~1 in Ref.~\cite{Giesler:2019uxc}) and the fitting window has length $T=100M$. 
All terms (\qnm{}s and both \dw{} models) contain two free parameters (the real and imaginary parts of the complex amplitude) and lines in Fig.~\ref{fig:mismatch} with the same number of free parameters should be compared. 
Before the peak, adding the \dw{} reduces the mismatch by several orders of magnitude; significantly more than adding either a constant-frequency \dw{} or a further overtone. 
It should be emphasized that the \dw{} term introduces only one additional complex amplitude, since its frequency and envelope are fixed by the universal constants, mass, and spin. The improvement over the \qnm{}-only models therefore does not come only from including a large number of additional degrees of freedom in the model. 

The mismatch alone is not sufficient to judge whether a mode in the model is required by the numerical data. 
To address this, the upper panel of Fig.~\ref{fig:mode_content} shows the mode content selected by the data as a function of the ringdown start time. 
This uses the Bayesian procedure of determining the mode content based on the Bayesian evidences presented in Ref.~\cite{Dyer:2025hdt}. 
At each start time, terms are added to the model from a list of candidates containing \qnm{}s, a constant offset, and both \dw{} models until no remaining candidate has a Bayes factor above a threshold equivalent to exclusion at $\sim 4\sigma$.  
A posterior predictive check indicates that the model is effective from $t_0 \approx -20M$.
While the \dw{} model is selected for $-25M \leq t_0 \leq 11M$, so is the constant-frequency \dw{} and, at several start times, every overtone and retrograde mode.
This indicates that, at these start times, the algorithm finds that additional terms improve the fit to the remaining signal but that the \dw{} term is not sufficient alone to capture the non-\qnm{} content at early times. 
We therefore compare this selection to the lower panel of Fig.~\ref{fig:mode_content}, which shows the order in which modes are selected by the algorithm. 
Here we see that the \dw{} mode is considered the second most `important' term after the $(2,2,0)$ \qnm{} up to $t_0 = 11M$. 
Then, as the \dw{} is damped super exponentially, it is overtaken by the first overtone, as expected.
Collectively, these figures highlight the importance of the \dw{} term in modeling a significant component of the early-ringdown signal. 

\begin{figure}[t]
    \centering
    \includegraphics[width=\linewidth]{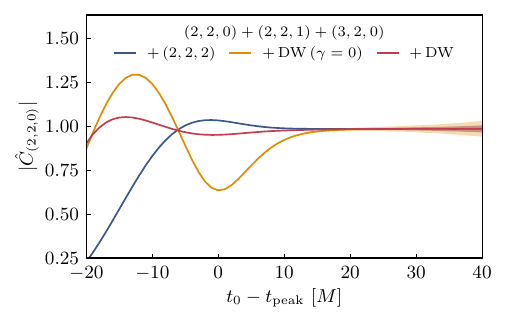}
    \caption{ \label{fig:amplitude_stability}
        Amplitude stability at early start times.
        This plot compares the stability of the decay-corrected amplitude $\hat{C}$ of the fundamental \qnm{} as a function of start time $t_0$ for three different models with the same number of parameters.
        All the models use the $(2,2,0), (2,2,1)$ and $(3,2,0)$ \qnm{}s.
        One model includes the $(2,2,2)$ \qnm{}, another includes the constant-frequency ($\gamma=0$) \dw{}, and the third includes the evolving-frequency \dw{}. 
        The shaded region indicates the 90\% credible interval. 
        The amplitude becomes much more stable at early times for models that include the \dw{}.
        This is additional evidence that the ringdown can be modeled at  earlier times when including the \dw{}. 
    }
\end{figure}

Finally, the stability of the fundamental \qnm{} amplitude is examined. 
Generally, if a model is a good description of the waveform, the decay-corrected amplitude $|\hat{C}|$ is expected to be approximately independent of the start time, at least over some range of ringdown start times.
Fig.~\ref{fig:amplitude_stability} shows the recovered amplitude of the $(2,2,0)$ \qnm{} for three models. 
The model containing \dw{} recovers an amplitude that is significantly more stable at times as far back as $t_0 \approx -15M$, well before the strain peak, $t_{\rm peak}$. 

These results indicate that the \dw{} model is able to improve the modeling of \gw{} data by shifting the start time before the peak, where the \snr{} is significantly higher.

\section{Reanalyzing GW250114} \label{sec:GW250114}

The results in Sec.~\ref{sec:NR} suggest that \bh{} ringdown can be modeled from $t_0 \gtrsim -15M$ when including the \dw{} model \eqref{eq:DW}, \eqref{eq:DWfrequency}. In this section, we test whether real data also supports this conclusion, by re-analyzing the late-time signal of \gw{250114}. We use the \ringdown{} package\footnote{That is, a slightly modified version that includes the option to fit the \dw{} \eqref{eq:DW}, available at \href{https://github.com/SeppeStaelens/ringdown/tree/dw-paper-v1}{\faGithub}.} \cite{Isi:2021iql}, which internally uses \numpyro{} \cite{Phan:2019elc, bingham2019pyro} to perform MCMC sampling.

This detection is the loudest event to date (\snr{} $\approx 80$), and has been used extensively in ringdown analyses, including tests of \gr{} and \bh{} spectroscopy \cite{LIGOScientific:2025rid, LIGOScientific:2025wao}. 
In particular, Ref.~\cite{LIGOScientific:2025rid} finds significant evidence for the presence of the $(2,2,1)$ overtone at start times in the range $[6M_f, 9M_f]$. However, the authors also note that \emph{``the unexpected decay of the overtone amplitude for $t_0 < 6M_f$ hints at unmodeled features in the data''}. 
This is partially alleviated in Ref.~\cite{LIGOScientific:2025wao}, which demonstrates that inclusion of a $(2,2,2)$ overtone in the model gives consistent amplitudes for the $(2,2,1)$ from $t_0= 3M_f$ onward, although the $(2,2,2)$ itself is never confidently detected. 

In Sec.~\ref{sec: main results}, we show that, using a model that contains \textit{only} $(2,2,0)$ and the \dw{}
\begin{enumerate}
    \item estimates of the final mass and spin are consistent with the IMR values using start times as early as $t_0 = -9M_f$ (Fig.~\ref{fig:mass_spin_posteriors});
    \item the evolution of the mode amplitudes is self-consistent over the range of start times $t_0 \in[-13M_f, 5M_f]$ (Fig.~\ref{fig:amplitudes_220_dw_221});
    \item for the range of start times $t_0 \in [6M_f, 9M_f]$, models that contain $(2,2,0)$ and \textit{either} $(2,2,1)$ \textit{or} the \dw{} are equally capable of fitting the data, and both give posteriors on the remnant mass and spin that are consistent with the IMR estimates (Fig.~\ref{fig:221 late}).
\end{enumerate}

This picture is further supported by free-frequency fits in Sec.~\ref{subsec: free freq fits}. 
Additionally, we show in Sec.~\ref{sec: subdom and spectro} that a model that includes $(2,2,0)$, the \dw{} and \textit{either} $(3,3,0)$ \textit{or} $(3,2,0)$ fits the data over an even longer time range, and the amplitude of the $\ell=3$ mode is significantly non-zero at start times $t_0 \leq -8M_f$.
Finally, we consider the inverse problem of extracting the parameters $\alpha,\beta,\gamma$ from the strain data itself.
Throughout this section, all masses and frequencies quoted are in the detector frame.

\subsection{Main results}\label{sec: main results}

For our first analysis, we fit four models to the publicly available strain data for \gw{250114}. Reference parameters (sky position, polarization angle and peak times) for the {\tt ringdown} analysis are fixed to those in Table~II of Ref.~\cite{LIGOScientific:2025rid}.
We have briefly considered the effect of varying $t_{\rm peak}$ within $\pm 0.5 M_f$, as this parameter enters Eq.~\eqref{eq:DWfrequency}. The small changes in the posteriors do not affect any conclusions presented here.

A $600\,\mathrm{s}$ stretch of data, centered on $t_{\rm peak}$, is downloaded at $16\,\mathrm{kHz}$ resolution for the two LIGO detectors. The start time $t_0$ is selected in this high-resolution data, which is then high-passed at $10\,\mathrm{Hz}$ and downsampled to $4096\,\mathrm{Hz}$. The central $300\,\mathrm{s}$ are kept, and used to estimate the PSD with Welch's method ($4\,\mathrm{s}$ windows).
We analyze segments of 0.2 seconds starting at $t_0 - t_{\rm peak} \in [-15, +10]\,M_f$, with $M_f = 68.4\,M_\odot$, the median IMR remnant mass ($1\,M_f = 0.337\,$ms). The IMR posterior is obtained from the GWTC-5.0 data release~\cite{GWTC5_PE_release}, and we pick the median of the estimates obtained with {\tt NRSur7dq4} \cite{Varma:2019csw}.

We use flat priors on the remnant mass $M_f \in [18.4, 90]\,M_\odot$ and spin $\chi_f \in [0, 0.99]$, and sample with NUTS (4 chains, $1000$ warm-up and $1000$ draws each). The upper limit on the remnant mass is motivated by Fig.~\ref{fig:mass_spin_posteriors} (see Sec.~\ref{sec: remnant parameters} below), which is initially obtained with a maximal prior mass of $118.4M_\odot$. In later analyses, however, this large upper limit causes several sampling chains to get stuck in regions with high remnant mass, where other modes take the role of the IMR fundamental. Where necessary, we also remove sampling chains whose median value for the fundamental frequency $f_{(2,2,0)}$ is not within 10\% of the IMR value.
Amplitudes are drawn from flat priors $A\in [0, 5\times10^{-20}]$.
For this analysis, we fix the constants $\alpha, \beta,\gamma$ to the values in Eq.~\eqref{eq: abg strain}.

\subsubsection{Remnant parameters}\label{sec: remnant parameters}

\begin{figure}[t]
    \centering
    \includegraphics[width=\linewidth]{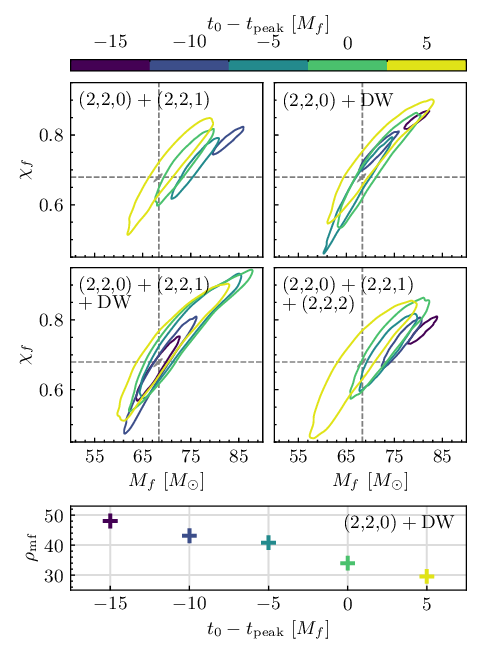}
    \caption{ \label{fig:mass_spin_posteriors} 
        Mass and spin posteriors for the remnant using four different models, at different start times. The (tiny) shaded region corresponds to the posterior based on the IMR analysis, and the median values are indicated with dashed lines. 
        The bottom panel shows the median network matched-filter \snr{} $\rho_{\rm mf}$ for the $(2,2,0)+\dw{}$ model, as a function of the start time. This figure uses the full mass prior with upper limit $M_f \leq 118.4 M_\odot$.
    }
\end{figure}

Fig.~\ref{fig:mass_spin_posteriors} compares the posteriors on the remnant mass and spin. Models that do not include the \dw{} only become consistent with the IMR values at start times $t_0 \gtrsim 0$. On the other hand, a model that contains $(2,2,0)$ and the \dw{} encapsulates the IMR values at $t_0 > -10M_f$, with the 90\% credible region in Fig.~\ref{fig:mass_spin_posteriors} being just short of encapsulating the IMR values at that start time. If we also include a $(2,2,1)$ mode, the IMR values are already contained at $t_0=-15M_f$.
By starting the ringdown analysis at a start time $t_0 = -10M_f$, instead of $t_0 = 5M_f$, the median network matched-filter \snr{} for the $(2,2,0)+$\dw{} model increases from $\approx 29$ to $\approx 43$, as reflected by the smaller posteriors.

\subsubsection{Amplitude consistency at early times}\label{sec: amplitudes early times}

\begin{figure}[t]
    \centering
    \includegraphics[width=\linewidth]{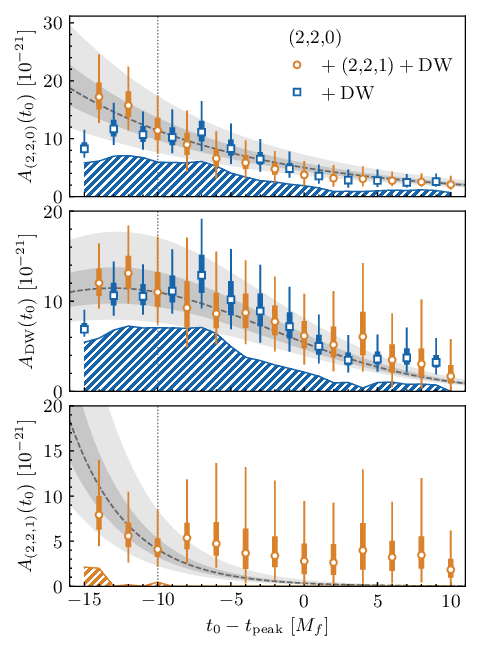}
    \caption{ \label{fig:amplitudes_220_dw_221} 
        The estimated amplitude of the (\textit{top}) $(2,2,0)$, (\textit{middle}) \dw{} and (\textit{bottom}) $(2,2,1)$ components as a function of start time $t_0$. We plot the median (circle) and the 50\% and 90\% credible intervals (thick, thin line), for two different models. 
        Finally, the dashed line and gray bands predict the median, 50\%, and 90\% credible intervals of amplitudes over time from the three-component fit at $t_0 = -10M_f$, marked by the dotted line. Hatched regions correspond to amplitudes that are excluded at $3\sigma$, following Ref.~\cite{LIGOScientific:2025rid}: in the top two panels, this is done for the two-mode model, in the bottom panel the hatched region corresponds to the three-mode model.
    }
\end{figure}

Of course, we need to ensure that the apparent consistency in Fig.~\ref{fig:mass_spin_posteriors} is not a result of overfitting. 
To assess whether the modes evolve self-consistently, we use $t_0=-10M_f$ as a point of reference: we extract the median from the amplitude posterior, as well as 50\% and 90\% credible intervals, and propagate the values to other start times using the expected evolution of the mode under consideration. This gives the dashed line and shaded regions in Fig.~\ref{fig:amplitudes_220_dw_221}, which illustrates how the amplitudes of the $(2,2,0)$ \qnm{} and \dw{} evolve self-consistently over the range $[-13M_f, 5M_f]$. At earlier start times, the estimated amplitudes are too small to be consistent, and the propagated estimated median is not included in the 90\% credible interval. After $t_0 = 5M_f$, the amplitude of the \dw{} component appears too large. There is a marginal outlier at $t_0 =-7M_f$, whose 90\% credible interval barely covers the propagated median.
Because of the flat priors in the mode amplitudes, we can determine the significance at which $A>0$, as done in Ref.~\cite{LIGOScientific:2025rid}: this results in the hatched regions in Fig.~\ref{fig:amplitudes_220_dw_221}, which are excluded at $3\sigma$.

When a $(2,2,1)$ \qnm{} is added to the model, its amplitude does not follow the expected exponential decay, and is only deemed significant at very early start times. The effect on the other mode amplitudes is limited, although the posteriors widen. At very early start times $t_0 \lesssim -13M_f$, the amplitudes of the other modes are now larger and more consistent with the propagated estimates. Overall, the results suggest that adding the $(2,2,1)$ \qnm{} to the $(2,2,0)+\dw$ model does not provide a better picture of the data over the range of start times considered.

\subsubsection{Mode content at later times}\label{sec: overtone}

\begin{figure}[t]
    \centering
    \includegraphics[width=\linewidth]{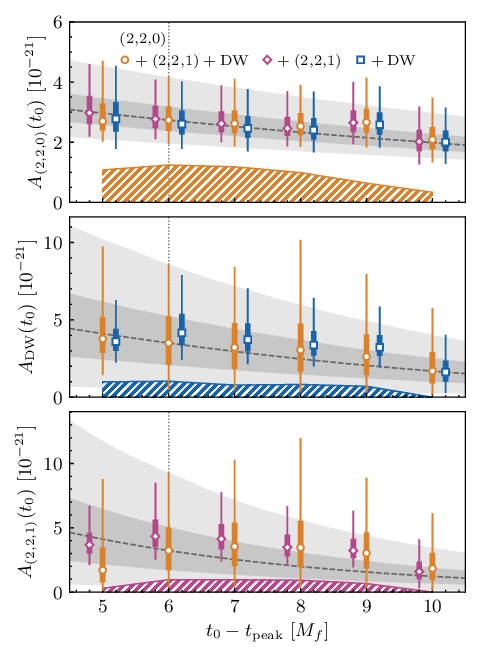}
    \caption{ \label{fig:221 late} 
        Same as Fig.~\ref{fig:amplitudes_220_dw_221}, now focusing on start times  $t_0 \in [5M_f, 10M_f]$. The dashed line and gray bands are predicted from the three-component model, with reference start time $t_0 = 6M_f$. Additionally, the $(2,2,0) + (2,2,1)$ model is now also included. In the bottom two panels, the hatched region corresponds to the two-mode models: the three-mode model does not exclude the amplitudes to be non-zero. In the top panel, the hatched region corresponds to the three-mode model, for reference.
    }
\end{figure}

\begin{figure*}[ht]
    \centering
    \includegraphics[width=0.9\linewidth]{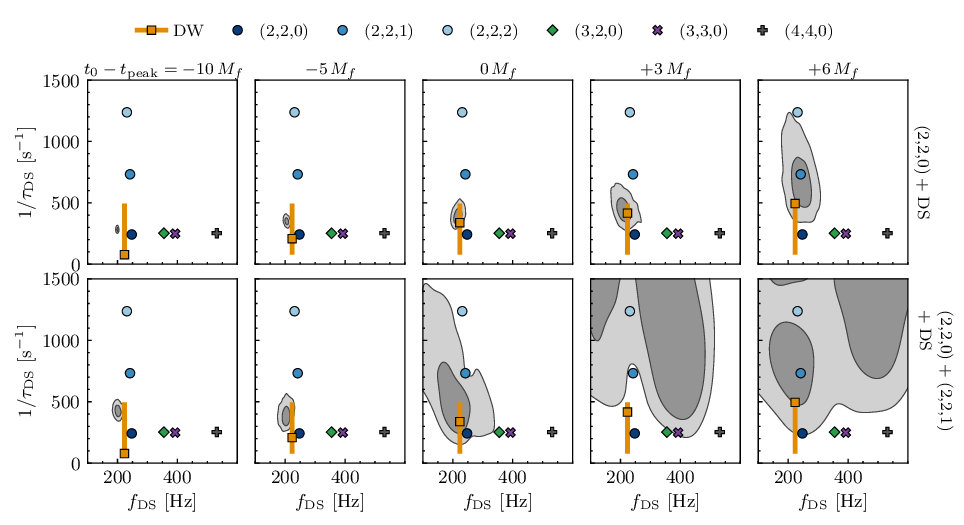}
    \caption{ \label{fig: freefreq no DW} 
        Free-frequency fits for \gw{250114} at various start times, for a model that contains only $(2,2,0)$, and one that also contains $(2,2,1)$. Markers indicate a set of \qnm{} frequencies, assuming the remnant mass and spin to be equal to the IMR estimates. The line and marker labeled \dw{} correspond to the instantaneous frequency of the \dw{}-component over the range $t_0 \in [-10M_f, 6M_f]$, and at the specific start time $t_0$ respectively. The posterior corresponds to the free frequency of the damped sinusoid that is fitted for.
    }
\end{figure*}

We now focus on the range of start times $t_0 \in [6M_f, 9M_f]$, where Ref.~\cite{LIGOScientific:2025rid} found significant evidence for the presence of the $(2,2,1)$ overtone, which we reproduce with a similar two-\qnm{} model. 
Interestingly, we find that a two-mode model that includes a \dw{} in addition to the $(2,2,0)$ \qnm{} provides a fit of comparable quality to the data, with virtually identical, though slightly broader posteriors on the remnant mass and spin. We computed Bayes factors with nested sampling (using \texttt{dynesty}) for $(2,2,0)+\dw{}$ against $(2,2,0)+(2,2,1)$, with identical priors for the second component. We find $|\ln B| \lesssim 1$ at $t_0 = 6M_f, 8M_f$, meaning that the data does not strongly prefer either model.

Figure~\ref{fig:221 late} shows the evolution of the component amplitudes for the two models, as well as a third model that includes all three components. The latter still exhibits a significant detection of the fundamental $(2,2,0)$ \qnm{}, but now fails to significantly identify either the $(2,2,1)$ overtone or the \dw{}. 
At this stage, these results simply show that, in this brief range of start times considered, the \dw{} and $(2,2,1)$ \qnm{} are somewhat degenerate, and the signal can be fitted well with either component: we revisit these observations in Sec.~\ref{subsec: free freq fits}. We underline that none of these observations as such suggest that the $(2,2,1)$ \qnm{} is not present in the signal: rather, the degeneracy means that it cannot be disentangled from the \dw{} at these start times. The main difference is that the \dw{} component can be consistently fitted to the signal over a broader range of start times.

\subsection{Free-frequency fits}\label{subsec: free freq fits}

In this section, we fix the remnant mass and spin to the IMR medians, and perform a series of free-frequency (FF) fits. This means that frequencies and damping times for the modes included are fixed as well, with only the amplitude and nuisance parameters varying. An additional damped sinusoid (DS) is fit, using flat priors on the real frequency $f \in [50,800]$\ Hz and inverse damping time $1/\tau \in [10,3000]$\ s${}^{-1}$.
This section uses a cheaper set-up for the data processing: the data is downloaded at 4096 Hz, and the noise spectrum is calculated with Welch's method from a stretch of 16\,s\footnote{We use the median from 7 overlapping 4\,s segments, which suppresses the contribution of the signal. We have tested that the final results are not very sensitive to this estimate by comparing it to the PSD of the GWTC-5 analysis and a Welch estimate from a stretch of data 1-2 minutes before the event.}, centered on $t_{\rm peak}$. Additionally, the amplitudes are marginalized over in the likelihood, which accelerates the fit \cite{Isi:2021iql}.

We start by doing FF fits to models that do \emph{not} include a \dw{} component: we consider a model that only has the fundamental $(2,2,0)$ \qnm{}, and a model that also contains the $(2,2,1)$ overtone. 
The posteriors on the DS frequency $f_{\rm DS}$ and damping time $\tau_{\rm DS}$ are shown in Fig.~\ref{fig: freefreq no DW}, for a range of start times $t_0 \in [-10M_f,6M_f]$. 
It is clear that, up to $t_0 = 0M_f$, the DS strongly favors a frequency and damping time close to that of the \dw{} component, regardless of whether a $(2,2,1)$ \qnm{} is included in the model or not. 
More precisely, the damping time is not close to the \textit{instantaneous} damping time indicated by the square marker: rather, the DS damping time tracks an \textit{effective} damping time, described in App.~\ref{app: effective damping time}.
The $(2,2,0)+$ DS model then sees the free $(f_{\rm DS}, \tau_{\rm DS})$ slowly shift towards the $(2,2,1)$ values at $t_0 = 6M_f$, while still being centered on the \dw{} values at $t_0 = 3M_f$. 

The $(2,2,0)+(2,2,1)+$ DS model, on the other hand, no longer has strong constraining power\footnote{At $t_0=3M_f$, the 90\% credible region excludes the $(2,2,1)$ in a notch, which is consistent with the mode already being included in the model.} after $t_0 = 0M_f$. 
This suggests that, somewhere in the range $[3M_f, 6M_f]$, the \dw{} becomes sufficiently subdominant --- in line with its super-exponential damping, see Fig.~\ref{fig:model} --- so that the next dominant frequency is now that of $(2,2,1)$;
this is in line with the detection of $(2,2,1)$ in the range $t_0 \in [6M_f, 9M_f]$, as reported in Refs.~\cite{LIGOScientific:2025rid, LIGOScientific:2025wao}. As noted in Sec.~\ref{sec: overtone}, a model that contains all three components is poorly constrained at these late start times, making a decisive conclusion on the mode content challenging.

\subsection{Subdominant modes and spectroscopy} \label{sec: subdom and spectro}

As established in Sec.~\ref{sec: amplitudes early times}, a model that contains a \dw{} in addition to $(2,2,0)$ appears to fit the data well over the range of start times $t_0 \in [-13M_f, 5M_f]$. In this section, we investigate where --- if at all --- subdominant modes can further improve the fits.
As noted in Sec.~\ref{sec: overtone}, the $(2,2,1)$ \qnm{} and \dw{} are somewhat degenerate in the range $t_0 \in [5M_f, 10M_f]$, and both modes could plausibly be present at these times. However, it was also shown that adding the $(2,2,1)$ overtone at earlier start times does not provide a consistent picture. Therefore, in this section, we explore whether \qnm{}s with $\ell=3,4$ can improve the model. The analysis set-up matches that of Sec.~\ref{sec: main results}.

\subsubsection{The $\ell=3,4$ sectors} \label{sec: l=3,4 sectors}

We perform a series of fits that include $(2,2,0)$, the \dw{} and one of the following three \qnm{}s: $(3,2,0), (3,3,0), (4,4,0)$. We focus on the results for $(3,3,0)$, and briefly summarize results for the other two cases at the end. 

\begin{figure}[t]
    \centering
    \includegraphics[width=\linewidth]{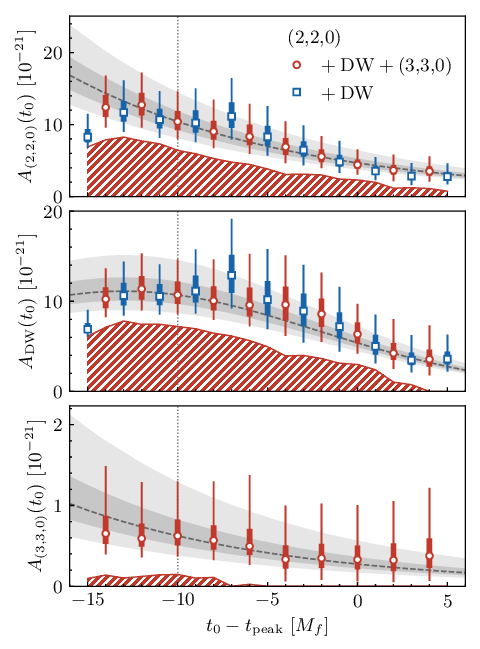}
    \caption{ \label{fig:330_QNM}
        The estimated amplitude of the (\textit{top}) $(2,2,0)$, (\textit{middle}) \dw{} and (\textit{bottom}) $(3,3,0)$ components as a function of start time $t_0$. We plot the median (circle) and the 50\% and 90\% credible intervals (thick, thin line), for models with and without the $(3,3,0)$-mode, at alternating start times. 
        Finally, the dashed line and gray bands predict the median, 50\%, and 90\% credible intervals of amplitudes over time from the fit at $t_0 = -10M_f$, marked by the dotted line. Hatched regions are excluded at $3\sigma$, following Ref.~\cite{LIGOScientific:2025rid}.
    }
\end{figure}

Figure~\ref{fig:330_QNM} shows the estimated amplitudes of the $(2,2,0)$, \dw{} and $(3,3,0)$ components as a function of start time $t_0$, at that start time. 
We observe that, with the exception of $t_0 = -15M_f$, the amplitudes evolve self-consistently over the entire time window.
At 9 of the 21 start times one (at $t_0 = -15, +5\,M_f$ two) of the four sampling chains are removed by the $f_{(2,2,0)}$ criterion of Sec.~\ref{sec: main results}: in these chains the $(3,3,0)$ takes the role of the fundamental, at remnant masses close to the upper prior limit. Remnant mass and spin are consistent with the IMR values from $t_0=-13M_f$ onward (as opposed to $t_0 = -9M_f$ when the $(3,3,0)$ \qnm{} is not included). A few start times show the predicted median being outside the 50\% credible interval, while remaining contained in the $90\%$ credible interval. The feature at $t_0 = -7M_f$ in the two-mode model disappears when an extra mode is included. The $(2,2,0)$ mode is non-zero at $>3\sigma$ at all start times, and the \dw{} is non-zero at $>3\sigma$ for $t_0 \leq +3M_f$. The $(3,3,0)$-mode is significantly non-zero for $t_0 \leq -8M_f$.

If we also include a $(2,2,1)$-component in the model, the results do not change significantly, but the significance of the $(3,3,0)$-mode decreases due to the broader posterior: it remains significant at start times $t_0\in [-13 M_f, -10M_f]$. The $(2,2,1)$-mode is not significant anywhere. 
This further underlines our conclusion that, when the \dw{} is part of the model, no $(2,2,1)$ \qnm{} is needed to model the data before $t_0 = 5M_f$.

We compare these observations to some additional FF fits (see Sec.~\ref{subsec: free freq fits}) that are presented in App.~\ref{app: additional figures Sec IV}. Figure~\ref{fig: free freq with DW} shows that for a range of start times $t_0 \in [-13M_f, -9M_f]$ the free DS component is drawn to a frequency and damping time compatible with those of $(3,2,0)$ and $(3,3,0)$. This further supports the picture of unmodeled features with a frequency close to the $\ell=3$ \qnm{s}.

It should be noted that the significance of the $(3,3,0)$ mode decreases uniformly in the start time if the \emph{unweighted} constants $\alpha,\beta,\gamma$ are chosen (cf.~Fig.~\ref{fig:parameter_training}). This suggests an alternative interpretation of the above results, where the $\ell=3$ \qnm{s} show up due to biased constants \eqref{eq: abg strain} in the \dw{} frequency \eqref{eq:DWfrequency}. We elaborate on this possibility in Sec.~\ref{sec: inverse problem}.

Additionally, we find qualitatively similar results for $(3,2,0)$. 
In binary systems with a mass ratio close to unity the $(3,3,0)$ mode is forced to vanish due to symmetry: a physical $(3,3,0)$ \qnm{} is therefore only compatible with a mass ratio distinct from unity. 
The posterior in Ref.~\cite{LIGOScientific:2025rid} constrains the mass ratio to be $q\geq 0.91$ at the 90\% credible level. 
The $(3,2,0)$ mode, on the other hand, appears in the $\ell=|m|=2$ spherical harmonic waveform mode due to spherical-spheroidal mode mixing.
Based on our experiments here, there is no reason to strongly prefer one over the other. 
In the next section, we show that a spectroscopy-like analysis seems to prefer a component at the frequency of $(3,3,0)$.

The $(4,4,0)$ mode is never attributed a significantly non-zero value for the amplitude, and hence we do not consider it further.

\subsubsection{Spectroscopy}\label{sec: spectroscopy}

As established by now, the data at start times $t_0 \in [6M_f, 9M_f]$ are commensurate with $(2,2,0)$ and either $(2,2,1)$ \textit{or} \dw{}. When all three modes are included, the amplitudes of the latter two are not significant and share the signal. Due to the lower estimated amplitude of $(2,2,1)$, its frequency deviations are more free to explore the parameter space: as a result, an attempt at extending the spectroscopy test of Refs.~\cite{LIGOScientific:2025rid,LIGOScientific:2025wao} does not significantly constrain $\delta f_{(2,2,1)}$ within the prior.

\begin{figure}[t]
    \centering
    \includegraphics[width=\linewidth]{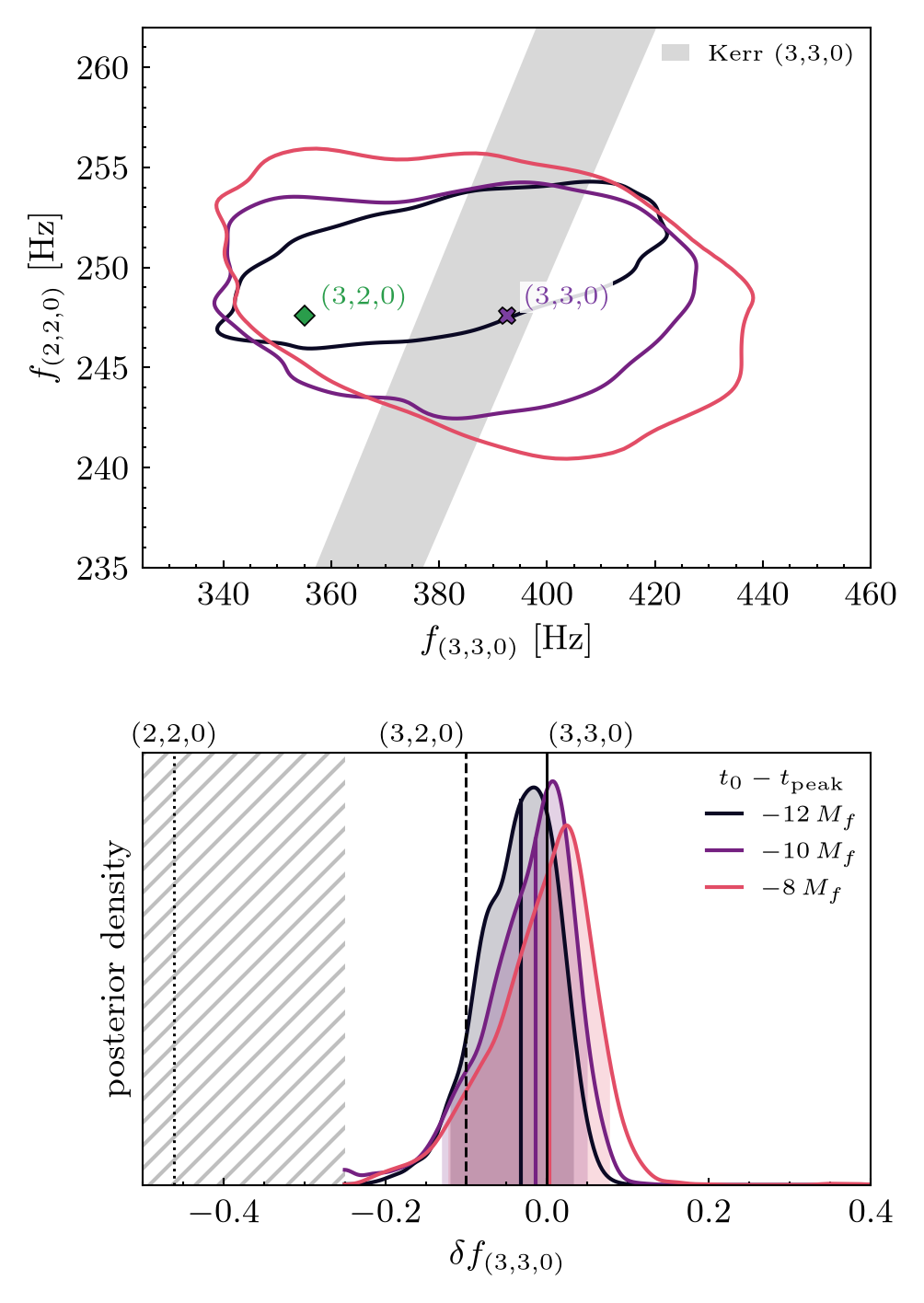}
    \caption{
        (\textit{top}) Posterior on the detector-frame frequencies of the $(2,2,0)$ and $(3,3,0)$ (including variable $\delta f_{(3,3,0)}$) \qnm{}s. The markers indicate these frequencies, assuming the IMR estimates. The marker labeled $(3,2,0)$ indicates where the frequency of the $(3,2,0)$ \qnm{} lives on the $f_{(3,3,0)}$-axis. The shaded region corresponds to combinations that are consistent with a Kerr \bh{}, for varied spin.
        (\textit{bottom}) Posterior distribution of $\delta f_{(3,3,0)}$ at three different start times $t_0$, with median and 90\% credible interval indicated. The hatched region is excluded by the prior. Values of $\delta f_{(3,3,0)}$ that shift the frequency to those of $(2,2,0)$ and $(3,2,0)$, \textit{assuming the IMR estimates for the remnant parameters}, are shown for comparison.
    } \label{fig: 330 spectroscopy} 
\end{figure}

Instead, we consider a spectroscopy test of the $(3,3,0)$ mode that is identified in Sec.~\ref{sec: l=3,4 sectors}: we assume that the frequency and damping time of $(2,2,0)$ are fixed to the Kerr values, and the evolution of \dw{} is prescribed by Eq.~\eqref{eq:DWfrequency} with constants \eqref{eq: abg strain}, but allow the frequency and damping time of the $(3,3,0)$ mode to vary.
The frequency and inverse damping time $\Gamma := 1/\tau$ are parametrized as
\begin{align}
    f_{(3,3,0)} &= f_{(3,3,0)}^{\rm Kerr}(M_f, \chi_f)\ \exp(\delta f_{(3,3,0)})\,, \\ 
    \Gamma_{(3,3,0)} &= \Gamma_{(3,3,0)}^{\rm Kerr}(M_f, \chi_f)\ \exp(\delta \Gamma_{(3,3,0)})\,, 
\end{align}
and priors on the deviation parameters are uniform in the intervals $\delta f_{(3,3,0)} \in [-0.25, 0.8], \delta \Gamma_{(3,3,0)}\in [-0.5, 0.5]$. The lower bound on $\delta f_{(3,3,0)}$ is chosen such that $f_{(3,3,0)} \gtrsim 305$\ Hz at the IMR remnant estimates, which avoids confusion with the $(2,2,0)$ frequency at 247\ Hz\footnote{Repeating this test with the $(3,2,0)$ \qnm{} frequency as a baseline, this same prior restricts $f_{(3,2,0)} \gtrsim 276$\ Hz at the IMR remnant parameters. However, we notice that the sampler still explores the $(2,2,0)$ frequency for different remnant parameters, leading to a significant posterior mass close to the lower boundary. This is shown in Fig.~\ref{fig: 320 spectroscopy} in App.~\ref{app: additional figures Sec IV}.}.

Figure~\ref{fig: 330 spectroscopy} shows the results of the analysis, which are consistent with $\delta f_{(3,3,0)} = 0$. Part of the posterior supports values of $\delta f_{(3,3,0)}$ that shift the frequency to that of the nearby $(3,2,0)$ \qnm{}. All of this is consistent with the FF fits in Fig.~\ref{fig: free freq with DW}, and the fact that the amplitude stability tests in Sec.~\ref{sec: l=3,4 sectors} look very similar for the $(3,2,0)$ and $(3,3,0)$ \qnm{}s. The modified inverse damping time $\delta \Gamma_{(3,3,0)}$ is not significantly constrained within the prior.

The posteriors in Fig.~\ref{fig: 330 spectroscopy} are considerably more constraining than those in Ref.~\cite{LIGOScientific:2025rid}, where $\delta f_{(2,2,1)} = 0.1^{+0.3}_{-0.3}$ is quoted: for reference, we obtain $\delta f_{(3,3,0)} = -0.03_{- 0.09}^{+0.06}$ (90\% credible interval) at $t_0 = -12 M_f$.
This may partly be due to the additional \snr{} that is available to fits performed at earlier start times, thus underlining the point made in Fig.~\ref{fig:summary}.

\subsection{Inverse problem}\label{sec: inverse problem}

We now consider the inverse problem: given the \gw{250114} data, and assuming that it contains a \dw{} component of the functional form~\eqref{eq:DW}, \textit{can we extract the constants $\alpha,\beta,\gamma$ that feature in the \dw{} frequency}~\eqref{eq:DWfrequency}? 
We choose Beta-distributed priors on all three constants, with shape parameters $(2,2)$ and ranges $\alpha \in [0,3]$, $\beta\in [0,1.5]$, $\gamma \in [0,0.05]$. We marginalize over the amplitudes and preprocess the data as in Sec.~\ref{subsec: free freq fits}, and cap the remnant mass below $90 M_\odot$.

\begin{figure}[t]
    \centering
    \includegraphics[width=\linewidth]{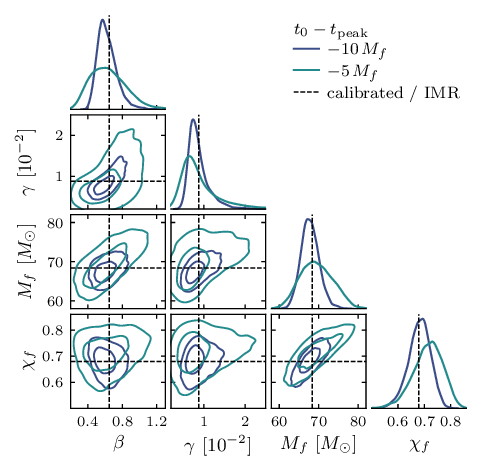}
    \caption{ \label{fig: inverse problem}
        Corner plot showing estimates of the parameters $\beta$, $\gamma$, obtained directly from the GW250114 data. Remnant mass and spin are allowed to vary too, and the model includes $(2,2,0)$, the \dw{} and $(3,3,0)$.
    }
\end{figure}

We find that, if $\alpha$ is allowed to vary, sampling chains easily get stuck in regions where the remnant parameters are very distinct from the IMR estimates (see, e.g., Fig.~\ref{fig: inverse problem alpha} in App.~\ref{app: additional figures Sec IV}). This appears to be the result of the real \dw{} frequency in \eqref{eq:DWfrequency} having too much freedom when $\alpha$ is allowed to vary alongside the remnant parameters, such that the \dw{} can mimic the part of the signal that is otherwise fit by the fundamental mode. 
Therefore, we fix $\alpha$ to the value in Eq.~\eqref{eq: abg strain}. 
Instead, we now allow the remnant properties to vary together with $\beta,\gamma$. We find that a model that includes $(2,2,0)$, $(3,3,0)$ and the \dw{} results in a posterior that is consistent with the IMR estimates and the calibrated values \eqref{eq: abg strain}, as shown in Fig.~\ref{fig: inverse problem}.
This is a good consistency check with respect to Sec.~\ref{sec: subdom and spectro}. 

Without the $(3,3,0)$ \qnm{}, the posteriors still contain the IMR remnant in the 90\% credible regions (see Fig.~\ref{fig: inverse problem no 330} in the App.~\ref{app: additional figures Sec IV}). At $t_0 = -10M_f$, however, the calibrated constants are marginally outside this region. This suggests that the free constants $\beta,\gamma$ are (partially) absorbing the signal that is otherwise modeled by the $(3,3,0)$ \qnm{}, which links back to the possibility that the $\ell=3$ \qnm{}-like mode may be an artifact of biased constants \eqref{eq: abg strain} (see Sec.~\ref{sec: l=3,4 sectors}).

The posteriors in Fig.~\ref{fig: inverse problem} can be compared against the spread in individual estimates for the \dw{} constants in Fig.~\ref{fig:parameter_training}. We see that the latter displays a tail with large values for $\gamma \gtrsim 0.01$, and a tail with low values of $\beta \lesssim 0.5$. We see that the tail in the posterior for $\gamma$ in Fig.~\ref{fig: inverse problem} is not too dissimilar. Low values for $\beta$ are also seen in Fig.~\ref{fig: inverse problem no 330}: that figure generally shows posteriors on $\beta,\gamma$ that are wider than the spread in Fig.~\ref{fig:parameter_training}, however.

\section{Discussion} \label{sec:discussion}

Black hole spectroscopy usually fits the ringdown following the merger of two \bh{}s with a superposition of constant-amplitude \qnm{}s, with frequencies predicted by perturbation theory. 
This model has been validated numerous times in numerical simulations and in \gw{} data, but it is demonstrably incomplete. 
The ringdown also contains power-law tails, nonlinear features and, as recent work has shown, a prompt contribution at early times: the \dw{}. 
The \dw{} was recently identified in the ringdown of GW250114~\cite{Lu:2025vol} using the rational filter. 
While it was initially associated with a source plunging toward the event horizon~\cite{Oshita:2025qmn}, later work has shown that it is more closely associated with the light ring.
The \dw{} is modeled as a linear property of the remnant \bh{}~\cite{Dyer:2026sox} and is much more prominent in the ringdown signal than either the linear power-law tails or nonlinear features such as the quadratic \qnm{}s. We note that some authors have recently investigated approaches that simultaneously model linear and nonlinear features of the ringdown \cite{Su:2026njh}.

If it is a property of the remnant, it is natural to ask whether a model of the \dw{} can be used alongside \qnm{}s to improve \bh{} spectroscopy. 
This work addresses this question using both numerical waveforms and GW250114, the loudest \gw{} signal to date. 
We fit a phenomenological model of the \dw{} based on the light ring that has a fixed real frequency and a linearly evolving decay rate.
This model includes three constants whose values are calibrated using 114 numerical simulations. 
This model produces a Gaussian envelope for the \dw{}, qualitatively similar to earlier semi-analytic calculations~\cite{Oshita:2025qmn, Kankani:2026byb}. 
We find that including the \dw{} provides three distinct improvements over \qnm{}-only ringdown fits:
\begin{enumerate}
  \item The \dw{} is identified in numerical signals using a Bayesian evidence criterion and, for the same number of free parameters, reduces the mismatch by several orders of magnitude compared with \qnm{}-only models.
  \item Including the \dw{} allows the ringdown analysis to start at earlier times, up to $\sim 10M -  15M$ before the peak of the strain, and therefore have access to higher \snr{}s.
  \item Performing ringdown analyses from these early start times and with higher \snr{}s allows us to search for additional, subdominant \qnm{}s; in the case of GW250114, we find indications of an $\ell = 3$ \qnm{}, either the $(3,3,0)$ or $(3,2,0)$ mode.
\end{enumerate}

Conclusion 1 is based on a pure time-domain analysis; although the relationship between the \dw{} and the rational filter has been discussed in several works~\cite{Ma:2026hcb, Cheung:2026gfd}, the filter is not used here. 
We do not put forward a specific physical origin for the \dw{}. In practice, it may relate to nonlinearities around merger, the dynamical excitation of the \qnm{}s, and possible interaction of the effective source with the light ring, which together display some degree of universality early in the ringdown. 

This bears directly on conclusion 2. 
\bh{} spectroscopy has traditionally used the peak of some quantity (e.g.\ the strain, the news, $\Psi_4$, or the flux), either in a single mode or summed over all modes, as a guide to the start time. 
It is generally agreed that \qnm{}s provide a good fit some time after this peak, although there is no well-defined notion of precisely when. 
Recent work in the point-particle limit has uncovered a sharp transition marking the time at which \qnm{}s converge, called the ``bounce time'' \cite{DeAmicis:2025xuh, DeAmicis:2026wqd}. 
Even more recently, a constant-amplitude regime has been identified, in which the dynamical evolution of the \qnm{} amplitudes stops and redshift terms cancel exactly in the waveform~\cite{Kuntz:2026crc}. 
While there is some work towards mapping this to the comparable-mass case, 
the exact equivalence is not yet fully understood. 
The conclusions we present here are complementary to this analysis. 
Rather than trying to identify the start time based on \qnm{} convergence or stability, we instead present a data-driven approach where the \dw{} is shown to give an improved fit to numerical signals.

With the \dw{} included, ringdown fits are possible from $\sim 10M -15M$ before the peak strain. In \cce{}:0001, the $(2,2,0)$ amplitude is stable back to this time, and the posterior predictive check passes from $t_0 \approx -20M$. For GW250114, a model that only includes the $(2,2,0)$ mode and the \dw{} results in mode amplitudes that evolve self-consistently from $t_0 \approx -13M_f$, and a remnant mass and spin that agree with the IMR estimates from $t_0 \approx -9M_f$. This is well before the strain peak, and before a common apparent horizon forms in the usual \sxs{} slicing. In general, this does not imply that the spacetime near the remnant is close to Kerr, nor that the \qnm{}s have reached a constant-amplitude regime; only that the signal is described by a small number of terms whose frequencies are fixed by the remnant. 

Our approach to modeling this early-time part of the ringdown is reminiscent of the \emph{close-limit approximation} \cite{Price:1994pm} which described two \bh{}s as a perturbation of a single \bh{}. 
The close-limit approximation was used as part of early efforts to model quasicircular inspirals and mergers; e.g.\ as part of the \emph{Lazarus project} \cite{Baker:2001sf}.

Ringdown models that include the \dw{} may alter the mode content that is inferred by other analyses. This relates to conclusion 3. On the one hand, we have demonstrated that, for \gw{250114}, the excess signal in the range of start times $t_0 \in [6M_f, 9M_f]$ (after $(2,2,0)$ is accounted for) can be equally well modeled by either the \dw{} or the first overtone $(2,2,1)$. Plausibly, both modes contribute to the signal in this regime, but they can not be disentangled. At start times $t_0 \lesssim 5M_f$, we do not find $(2,2,1)$ to significantly improve the model once the \dw{} is included. On the other hand, the newly available range of early start times can enable the detection of subdominant and/or rapidly decaying \qnm{}s: our analyses present a consistent picture of an $\ell=3$ mode that is detectable at start times $t_0 \leq -8M_f$. While the real part of the frequency suggests that this mode matches the $(3,3,0)$ \qnm{}, the estimated mass-ratio of \gw{250114} ($q\geq 0.91$) suggests that the nearby $(3,2,0)$ \qnm{} would be a more physically motivated candidate. We highlight, however, that changing the calibrated constants \eqref{eq: abg strain} can reduce the significance of this added component.

The \dw{} model has several limitations. 
The constants $(\alpha, \beta, \gamma)$ are fixed, although Fig.~\ref{fig:parameter_training} shows a systematic drift in $\beta$ and $\gamma$ with remnant spin. 
The model is also calibrated only on the $\ell = |m| = 2$ mode of non-precessing simulations. 
Modeling the \dw{} in higher harmonics would be a natural extension. We have thus far only applied the model to four \gw{} events\footnote{In addition to \gw{250114}, presented here, we have briefly analyzed \gw{240920\_124024}, \gw{231226\_101520} and \gw{250207}. The results for these other events will be presented elsewhere.}. Given the improved modeling capabilities introduced by the \dw{}, it would be natural to extend this to a larger analysis of the LVK catalog. This is left to future work. 

By including the \dw{}, we can extend ringdown analyses to start times before the peak of the strain, where the signal is loud, at the cost of only one additional complex amplitude (far fewer than a \qnm{}-only model). We therefore suggest that the \dw{} be included alongside \qnm{}s in future ringdown analyses, both to increase the \snr{} available for \bh{} spectroscopy and to avoid attributing early non-\qnm{} signals entirely to overtones.

\section*{Acknowledgments} 

The authors thank Daniela Cors Agullo, Mark Cheung, Adrian Chung, Tamanna Jain, Tomasz Kinowski, Gareth Marks and Ulrich Sperhake for many useful discussions about this work.
We also thank Neil Lu, Harrison Siegel, Carlos Lousto, Juan Calderon Bustillo, and Christopher Berry for comments on an early draft of the manuscript.

R.D. is supported by the Science and Technology Facilities Council (ST/Y509139/1).
S.J.S. is supported by the Centre for Doctoral Training at the University of Cambridge funded through STFC (ST/W006812/1, 2882538).

The large language model (LLM) \texttt{Claude Opus 5.5} was used in preparing analysis and plotting scripts in the work, under close supervision by R.D. and S.J.S.

This material is based upon work supported by NSF's LIGO Laboratory which is a major facility fully funded by the National Science Foundation.

\section*{Author Contributions}
The author list is alphabetical.
R.D. proposed the evolving \dw{} model used in the paper and performed the analyses of the numerical simulations in Sec.~\ref{sec:NR}.
C.J.M. implemented the first \dw{} model and performed early versions of the analyses to verify the concept.
S.J.S. performed the analysis of \gw{250114} in Sec.~\ref{sec:GW250114}.
All authors contributed to interpreting the results and writing of the paper.

\section*{Data Availability} 

This work uses \gw{} data from GWOSC \url{https://gwosc.org/}. 
The NR analyses are available at \href{https://github.com/Richardvnd/direct_waves_modelling}{\faGithub}~\cite{direct_waves_modelling_NR}.
A notebook that reproduces some of the results for \gw{250114} is available at \href{https://github.com/SeppeStaelens/GW250114-direct-wave/tree/dw-paper-v1}{\faGithub}~\cite{direct_waves_modelling_GW250114}. Depending on the software environment, rerunning the notebook may give posteriors that differ from the figures in this paper within sampling noise.

\bibliographystyle{apsrev4-2}
\bibliography{references}

\appendix

\section{Sensitivity to choice of \dw{} parameters} \label{app:sensitivity}

\begin{figure}[t]
    \centering
    \includegraphics[width=\linewidth]{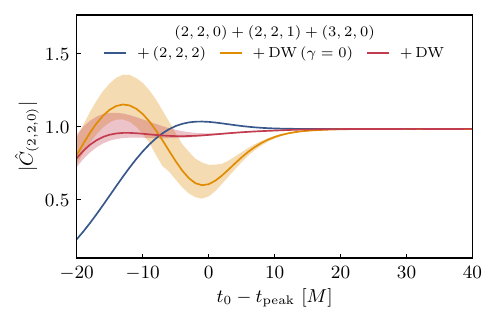}
    \caption{ \label{fig:sensitivity_amp_stab} 
    Fig.~\ref{fig:amplitude_stability} is replotted but with lines showing the amplitude recovered from \dw{} constants calibrated on CCE:0001 alone, and the shaded regions showing the $1\sigma$ interval obtained by drawing from a full distribution of simulations used for training.
    }
\end{figure}

The analysis presented in the main paper uses the constants of Eq.~\eqref{eq: abg strain} for modeling the \dw{}. This appendix investigates the sensitivity to this choice of parameters. In Fig.~\ref{fig:sensitivity_amp_stab} we reproduce Fig.~\ref{fig:amplitude_stability} for a range of \dw{} models determined from the individual, spin-weighted $(\alpha, \beta, \gamma)$ per-simulation values in Fig.~\ref{fig:parameter_training}. Modeling the span of parameters as a Gaussian mixture, we reproduce the same fit for a range of samples. We plot the `best' value obtained from parameters trained solely on \cce{}:0001 as a bold line and shade the $1\sigma$ range for the $(2,2,0)$ amplitude recovered across many fits. The relatively small variation in the recovered amplitude indicates that any reasonable choice for averaging $(\alpha, \beta, \gamma)$ would give the same conclusion reached in the main text; namely that a much more stable amplitude is recovered for the $(2,2,0)$ when including the \dw{} term. 

\section{Effective damping time}\label{app: effective damping time}

Figure~\ref{fig: freefreq no DW} in Sec.~\ref{subsec: free freq fits} presents the results of fitting a free DS in addition to the $(2,2,0)$ fundamental mode to the \gw{250114} data. As discussed, the real part of the DS frequency is very close to, albeit slightly smaller than, the real part of the \dw{} frequency. The estimated damping time, however, does not seem to match the \textit{instantaneous} damping time of the \dw{} (as predicted from Eq.~\eqref{eq:DWfrequency})
\begin{equation}
    \tau_{\rm inst}^{-1}(t_0) = \beta \lambda_{\rm LR} + \gamma \frac{(t_0-t_{\rm peak})}{M_f^2}\,,
\end{equation}
very well, especially at early start times. In this Appendix, we illustrate briefly how this is compatible with the DS fitting the \dw{} component of the signal.

\begin{figure}
    \centering
    \includegraphics[width=\linewidth]{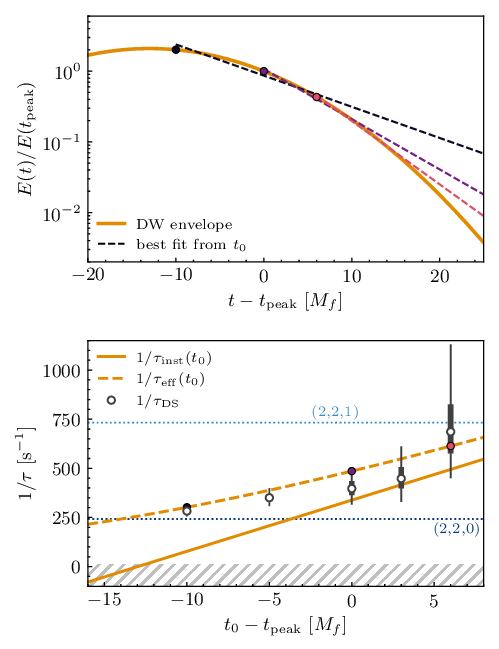}
    \caption{(\textit{top}) Envelope \eqref{eq: DW envelope} of the \dw{} component, as well as the best fitting decaying exponential, at several start times.
    (\textit{bottom}) Comparison of $\tau_{\rm inst}$ and $\tau_{\rm eff}$ as a function of start time. The damping times of the fundamental $(2,2,0)$ mode and $(2,2,1)$ overtone are shown for reference.
    The black markers and error bars represent the median, 50\% and 90\% credible intervals for the inverse damping time of the DS inferred in the FF fits in Fig.~\ref{fig: freefreq no DW}.
    The colored markers correspond to those in the top panel.
    The hatched region corresponds to damping times excluded by the prior.
    }\label{fig: effective damping time} 
\end{figure}

\begin{figure*}[t]
    \centering
    \includegraphics[width=\linewidth]{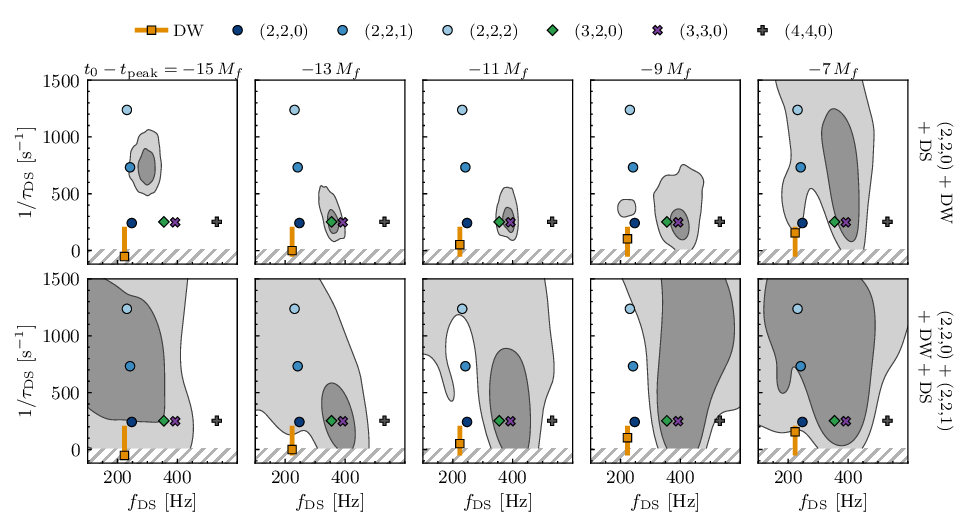}
    \caption{ \label{fig: free freq with DW} 
        Free-frequency fits for \gw{250114} at early start times, for a model that contains $(2,2,0)$, the \dw{} and one that also contains $(2,2,1)$. Markers indicate a set of \qnm{} frequencies, assuming the remnant mass and spin to be equal to the IMR estimates. The line and marker labeled \dw{} correspond to the instantaneous frequency of the \dw{}-component over the range $t_0 \in [-15M_f, -7M_f]$, and at the specific start time $t_0$ respectively. The posterior corresponds to the frequency and damping time of the DS that is fitted for.
    }
\end{figure*}

\begin{figure}
    \centering
    \includegraphics[width=\linewidth]{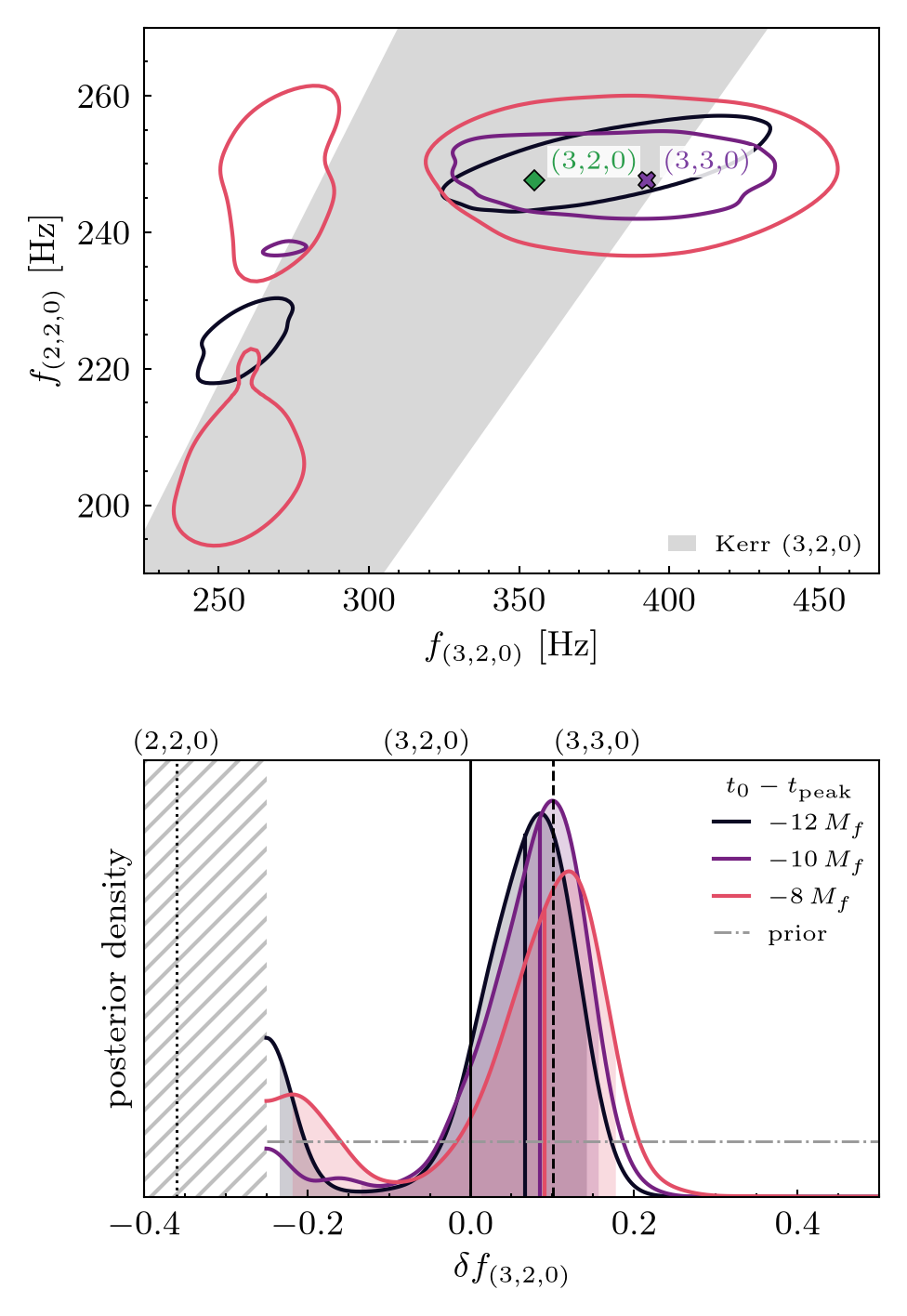}
    \caption{ \label{fig: 320 spectroscopy} 
        (\textit{top}) Posterior on the detector-frame frequencies of the $(2,2,0)$ and $(3,2,0)$ (including variable $\delta f_{(3,2,0)}$) \qnm{}s. The markers indicate these frequencies, assuming the IMR estimates. The marker labeled $(3,3,0)$ indicates where the frequency of the $(3,3,0)$ \qnm{} lives on the $f_{(3,2,0)}$-axis. The shaded region corresponds to combinations that are consistent with a Kerr \bh{}, for varied spin.
        (\textit{bottom}) Posterior distribution of $\delta f_{(3,2,0)}$ at three different start times $t_0$, with median and 90\% credible interval indicated. The hatched region is excluded by the prior. Values of $\delta f_{(3,2,0)}$ that shift the frequency to those of $(2,2,0)$ and $(3,3,0)$, \textit{assuming the IMR estimates for the remnant parameters}, are shown for comparison. This figure should be compared to Fig.~\ref{fig: 330 spectroscopy}.
    }
\end{figure}

We define the envelope of the \dw{},
\begin{equation}\label{eq: DW envelope}
    \frac{E(t)}{E(t_{\rm peak})} = \exp\left\{ -\beta\lambda_{\rm LR}(t-t_{\rm peak}) - \frac{\gamma}{2M_f^2}\left(t - t_{\rm peak}\right)^2 \right\}\,,
\end{equation}
and show it in the top panel of Fig.~\ref{fig: effective damping time}: the parabolic shape (due to the log-scaled vertical axis) is also visible in Fig.~\ref{fig:model}. The DS, however, has a linear envelope with these axes, and hence it can not fit the \dw{} envelope exactly. 

We define the \textit{effective damping time} $\tau_{\rm eff}(t_0)$ to be the damping time inferred by a least-squares fit of a decaying exponential to the \textit{noiseless} envelope \eqref{eq: DW envelope} over the range $[t_0, t_0 + T]$, where $T=0.2$\ s (the fit duration used throughout the entire text).
The top panel of Fig.~\ref{fig: effective damping time} shows the best-fit exponential to the \dw{} envelope, for several start times.
The bottom panel of that same figure now compares $\tau_{\rm inst}$ and $\tau_{\rm eff}$, as a function of start time. We also illustrate the results of the FF fits in Fig.~\ref{fig: freefreq no DW} for the $(2,2,0)+$DS model: at early start times, the estimated damping time $\tau_{\rm DS}$ is close to $\tau_{\rm eff}$. In the range $t_0 \in [0M_f, 3M_f]$, the estimated damping time sits between $\tau_{\rm eff}$ and $\tau_{\rm inst}$. It should be noted that this is a rough comparison: $\tau_{\rm eff}$ does not take into account the noise that is present in the FF fits, the presence of the $(2,2,0)$ \qnm{}, or the fact that the real frequency in the FF fits is slightly smaller than that of the \dw{}.

\begin{figure}[t]
    \centering
    \includegraphics[width=\linewidth]{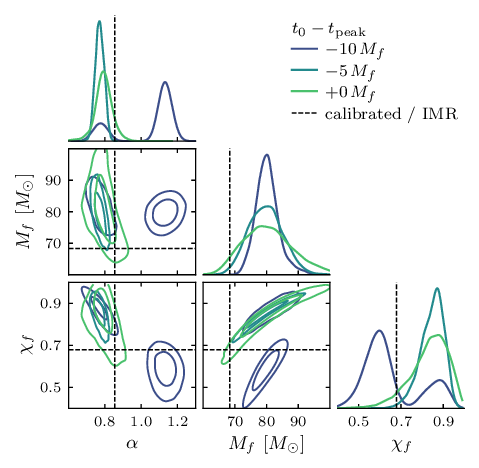}
    \caption{ \label{fig: inverse problem alpha}
        Corner plot showing estimates of the parameter $\alpha$, obtained directly from the GW250114 data. Remnant mass and spin are allowed to vary too, and the model includes only $(2,2,0)$ and the \dw{}. Note that the maximum mass in the prior is loosened to $118.4\, M_\odot$ in this case.
    }
\end{figure}

\begin{figure}[b]
    \centering
    \includegraphics[width=\linewidth]{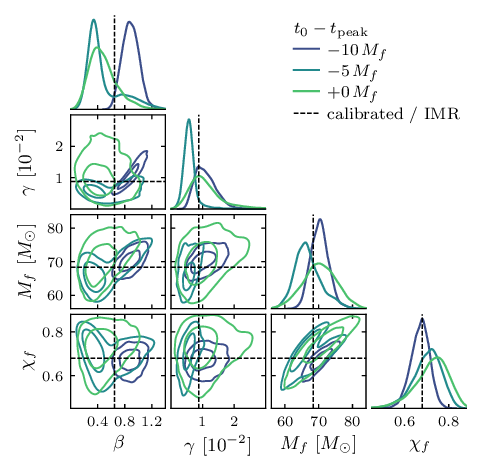}
    \caption{ \label{fig: inverse problem no 330}
        Corner plot showing estimates of the parameters $\beta$, $\gamma$, obtained directly from the GW250114 data. Remnant mass and spin are allowed to vary too, and the model includes only $(2,2,0)$ and the \dw{}. One sampling chain at $t_0 = -10M_f$ is dropped as it was stuck on high remnant masses. This figure should be compared to Fig.~\ref{fig: inverse problem}.
    }
\end{figure}

\section{Additional figures for Sec.~\ref{sec:GW250114}}
\label{app: additional figures Sec IV}

This Appendix collects some additional results and figures for the analyses in Sec.~\ref{sec:GW250114}. 

Figure \ref{fig: free freq with DW} presents some FF fits (see Sec.~\ref{subsec: free freq fits}) at early start times, for models that include the fundamental $(2,2,0)$ \qnm{}, the \dw{}, a DS and in one case the overtone $(2,2,1)$. For the model without the overtone, the posterior clearly favors parameters that are commensurate with $(3,2,0),(3,3,0)$ at start times $t_0 \in [-13M_f, -9M_f]$. At later times, the posterior broadens. When the overtone $(2,2,1)$ is included, the posterior is relatively broad at all times, but the 50\% credible regions at $t_0 \in \{-13M_f, -11M_f\}$ are still suggestive of the $\ell=3$ sector.

In Fig.~\ref{fig: 320 spectroscopy}, we repeat the spectroscopy analysis of Sec.~\ref{sec: spectroscopy} with respect to a $(3,2,0)$ \qnm{}, rather than $(3,3,0)$. The top panel clearly shows that, even with the prior $\delta f_{(3,2,0)} \geq -0.25$, some chains explore the regime where the $(3,2,0)$ \qnm{} sits at $\sim 250$ Hz, which is where the $(2,2,0)$ fundamental mode corresponding to the IMR remnant parameters sits. These fits should be disregarded. Nevertheless, the part of the posterior that does correspond to the actual remnant parameters is peaked around $\delta f_{(3,2,0)} \approx 0.1$, making it commensurate with the $(3,3,0)$ \qnm{} frequency for the IMR parameters. This motivates presenting the results starting from $(3,3,0)$ in the main text.

Figure \ref{fig: inverse problem alpha} shows the results for the inverse problem (see Sec.~\ref{sec: inverse problem}), with $\alpha$ allowed to vary alongside the remnant parameters, for a model that only includes $(2,2,0)$ and the \dw{}. At start times $t_0 \in \{-5M_f, 0M_f\}$, the posteriors prefer a more massive, rapidly spinning remnant. The parameter $\alpha$ is shifted towards a value that is smaller than the calibrated one, to keep the physical frequency of the \dw{} consistent with the data. At start time $t_0 = -10M_f$, we see that three out of four chains explore a different solution, which is again more massive than the IMR estimate, but now spinning more slowly: $\alpha$ is shifted to higher values, and the \dw{} starts playing the role of the fundamental mode.
When a $(3,3,0)$ \qnm{} is included in the model, $\alpha$ and the remnant properties remain poorly constrained due to the large freedom in the real frequency of the \dw{}, and the added \qnm{} can now also act as the fundamental mode. These results highlight that it is challenging to vary $\alpha$ in conjunction with the remnant parameters, prompting us to fix the former in Sec.~\ref{sec: inverse problem}.

Finally, Fig.~\ref{fig: inverse problem no 330} shows the results for the inverse problem in Sec.~\ref{sec: inverse problem} when a $(3,3,0)$ \qnm{} is not included in the model. 

\section{Start time} \label{app:start_time}

\begin{figure*}
    \centering
    \includegraphics[width=0.87\linewidth]{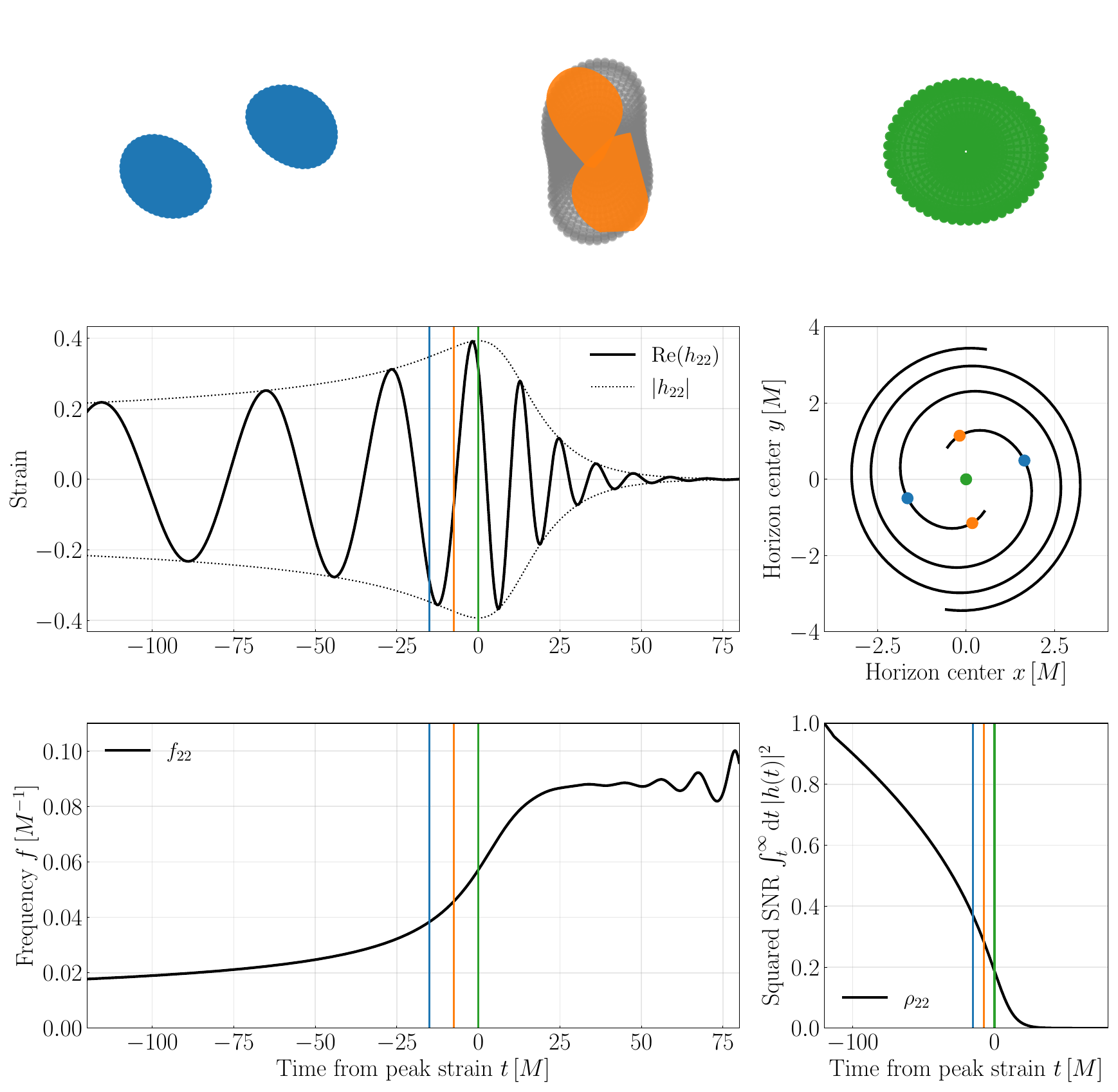}
    \caption{ \label{fig:summary} 
        Illustration of several important quantities around the time of merger for the  equal-mass, non-spinning, quasicircular \sxs{}:BBH:1155 simulation.
        \emph{Top left:} the $\ell=m=2$ mode strain plotted for $-120\leq t/M\leq 80$, measured from the peak of the strain.
        \emph{Bottom left:} the frequency of the $\ell=m=2$ mode over this time range.
        \emph{Bottom right:} the (white-noise) squared \snr{} in the $\ell=m=2$ mode when analyzing the data starting at a time $t$ and integrating to $t\rightarrow\infty$; this is normalized to unity at the start of the time range.
        \emph{Top right:} the trajectories of the centers of the two apparent horizons over the part of the time range where two horizons are found; note that these quantities are gauge dependent and are only intended to be illustrative.
        On all plots, the times $t=-15M$, $t=-7.5M$, and $t=0$ are indicated in blue, orange and green respectively; the middle of these three times was chosen because it is the first time at which a single common horizon is found.         
    }
\end{figure*}

This paper argues that the ringdown can be considered to start much earlier than previously thought; around $\sim10M- 15M$ before the time of peak strain as opposed to $\sim 5M$ after it. 
In order to give a rough idea of what this implies for data analysis and how these times relate to other commonly used waveform quantities, we provide the illustrations in Fig.~\ref{fig:summary}.
This shows the strain, frequency and signal-to-noise ratio (\snr{}) as a function of time around the merger, as well as some details of the apparent horizons.
These quantities are from the equal-mass, non-spinning, quasicircular \bh{} inspiral \sxs{}:1155.

\end{document}